\documentclass[aps,prd,reprint,superscriptaddress,nofootinbib,floatfix,longbibliography]{revtex4-2}
\usepackage{amsmath,amssymb,bm,graphicx,slashed}

\newcommand{\thetakzero}{\theta_{\kappa,0}}
\newcommand{\thetaf}{\theta_f}

\newcommand{\dd}{\mathrm{d}}
\newcommand{\ii}{\mathrm{i}}

\usepackage[colorlinks=true,linkcolor=blue,citecolor=blue,urlcolor=blue]{hyperref}
\newcommand{\nh}{\hat{\bm n}}
\newcommand{\tht}{\hat{\bm t}}
\newcommand{\Tr}{\operatorname{Tr}}
\newcommand{\Real}{\operatorname{Re}}
\newcommand{\Imag}{\operatorname{Im}}
\newcommand{\PB}{\mathcal P_{\mathcal B}}
\newcommand{\RB}{R_{\mathcal B}}
\newcommand{\uu}{\uparrow\uparrow}
\newcommand{\dn}{\downarrow\downarrow}
\newcommand{\ket}[1]{\lvert #1\rangle}
\newcommand{\refq}{Q_{\rm ref}}
\newcommand{\MeV}{\,\mathrm{MeV}}
\hypersetup{pdftitle={Spin polarization in Breit--Wheeler pair production by linearly polarized vortex photons},pdfauthor={Ji-Yuan Liu}}
\begin{document}
\title{Spin polarization in Breit--Wheeler pair production\texorpdfstring{\\}{ }by linearly polarized vortex photons}
\author{Ji-Yuan Liu}
\email{liujy@tjut.edu.cn}
\affiliation{Tianjin Key Laboratory of Quantum Optics and Intelligent Photonics, School of Physical Science and Technology, Tianjin University of Technology, Tianjin 300384, China}
\begin{abstract}
The spin of a lepton produced by two photons can probe coherence between incident momenta even when each momentum component of each photon is linearly polarized. We study this effect in tree-level Breit--Wheeler pair production. Two linearly polarized plane waves give zero single-lepton polarization at every outgoing momentum. For two ideal Bessel photons of equal transverse momentum magnitude, shifting both angular momentum projections along a common axis by the same integer leaves the relative phase of the two incident paths unchanged. In normalized wave packets, pairs of unequal radii can reach the same final state and acquire different phases under this shift. The varying polarization vectors on the two cones weight the transverse spin-triplet amplitudes differently. Their interference favors one of the two parallel-spin outcomes. For coincident packets with equal projections, reversing both projections interchanges these outcomes and reverses the electron and positron polarizations. In an example with MeV photons the polarization along the common axis reaches $83.6\%$ on the angular grid. Integrating over all relative directions in a finite bin of pair four-momentum gives $52.6\%$ polarization for each lepton and a probability of $5.85\times10^{-8}$ per incident pair. The packets with unit projections retain $69\%$ of the yield of packets with zero projections and identical momentum spectra and local polarizations. The absolute probability of parallel spins increases, with a ratio of $5.33$ between the favored and disfavored orientations. Spin-resolved pair production thus distinguishes azimuthal phases that are invisible in the equal-radius limit.
\end{abstract}
\maketitle

\section{Introduction}
The phase winding of an optical vortex assigns orbital angular momentum to light in a paraxial mode~\cite{VortexAllen,Vortex03}. In momentum space the phase winds around the beam axis, while the polarization vector must remain transverse to each plane-wave momentum. As the cone widens, the rotation of this vector becomes essential to the relation between helicity, orbital motion and the conserved projection of total angular momentum~\cite{Vortex59}. Two beams with the same angular intensity distribution and the same helicity populations can therefore couple differently to matter. An example at optical wavelengths is the excitation of an electric octupole transition in a trapped ion near the dark center of a vortex~\cite{Vortex76}. At nuclear energies, the dependence of multipole excitation on photon angular momentum and target position has been proposed as a means of separating giant resonances~\cite{Vortex79}.

High-energy vortex photons offer a way to study these degrees of freedom in elementary collisions~\cite{Vortex08}. In backward Compton scattering a photon can gain a large longitudinal momentum while retaining the transverse momentum structure of the incident light~\cite{Vortex101}. Experimental evidence for vortex $\gamma$ rays has been reported in all-optical inverse Compton scattering~\cite{Vortex64}. In nonlinear Compton scattering, the angular momentum of a circularly polarized driving field can feed orbital motion of the emitted photon~\cite{Vortex89}. Resolving both electron states and the photon in vortex modes tracks how this angular momentum is shared~\cite{Vortex29}. Two-color driving fields can select the helicity and vortex charge of the emitted photon~\cite{Vortex100}. Overlapping harmonics can instead populate a coherent superposition of orbital modes at fixed helicity~\cite{Vortex66}, and shaping the electron packet offers a further means of selecting these modes~\cite{Vortex65}. Rotating electron beams can generate an angular pattern of polarization described by the Stokes parameters averaged in each observation direction~\cite{VortexHybrid}. Of particular interest here are proposed vector vortex $\gamma$ rays with opposite windings in the two helicity components~\cite{Vortex88}. Their polarization can vary around a cone even when the local helicity populations are equal.

In a collision the observable consequences of phase winding depend on which momenta are resolved. With one Bessel particle and a plane-wave partner, exact measurement of the final momenta fixes the incident plane-wave component. A related loss of phase information occurs in Compton scattering on a plane-wave electron, where tracing over the recoil leaves only momentum-diagonal elements of the incident photon density matrix~\cite{Vortex67}. With two Bessel particles there are generically two solutions, related by reflection about the total transverse momentum~\cite{Vortex05}. They form a double slit in momentum space~\cite{Vortex34}. This interference produces fringes in resonance production~\cite{Vortex130} and can probe the difference of Coulomb phases at two momentum transfers in elastic electron scattering~\cite{Vortex60,Vortex131}. A vortex phase can also shift the transverse momentum distribution through its local gradient, as in scattering of an x-ray pulse by an intense vortex laser~\cite{Vortex63}. For two incident Bessel beams the two paths can carry different spin amplitudes. Beams with equally populated helicities at fixed angular momentum projections can produce a polarized vector meson~\cite{Vortex31,Vortex07}. In twisted $e^-e^+\to\mu^-\mu^+$, interference of the two incident currents can change the entire outgoing two-spin state~\cite{Vortex117}.

An ideal Bessel state fixes the radius of the transverse momentum ring. Ivanov and Serbo constructed packets by superposing radii and studied the orbital helicity of a scattered packet about its mean propagation direction~\cite{Vortex06,VortexErr}. In relativistic packet scattering, spectral phase gradients enter together with the impact parameter, and the transverse coherence length sets the scale over which different momenta interfere~\cite{Vortex12,Vortex35}. Shaping an electron wave packet can, for example, redirect bremsstrahlung through interference between incident components~\cite{Vortex36}. In collisions of finite vortex packets the momentum spread affects threshold behavior~\cite{Vortex27}, while the phase winding can leave oscillations in the distribution of total momentum~\cite{Vortex132}. For high-energy Laguerre--Gaussian beams the mode indices and transverse offset determine the positions of momentum-space zeros under quite general conditions~\cite{Vortex17}. In calculations of quark scattering, specifying a relative displacement of the incident packets allowed the initial orbital motion to be related to the polarization of a scattered quark~\cite{VortexZhang2019}. Here the beams can be coaxial. Even then, the radial profile matters for spin. Different spin amplitudes need not vanish at the same momenta, so a change of the incident spectrum can redistribute events among spin channels.

Two-photon pair production, introduced by Breit and Wheeler~\cite{VortexBW}, provides a particularly sensitive probe of this redistribution. The polarized tree-level cross section contains terms independent of the final spins, terms linear in either spin, and bilinear correlations~\cite{Vortex112,Vortex107}. Linear polarization of the photons affects the angular distribution and the two-spin correlations. In the case of emission at right angles to the photon axis, for example, the joint probabilities for two spin measurements can depend on the axes even when either measurement alone gives equal probabilities~\cite{Vortex108}. Yet every term linear in a final spin in Eqs.~(B2) and (B3) of Zhao \textit{et al.}~\cite{Vortex107} contains the circular Stokes parameter of at least one photon. For two linearly polarized plane waves both single-spin vectors vanish at each final momentum. Any nonnegative probability average over such collisions preserves this zero, even if the polarization axes vary with the incident momenta.

The distinction between orbital anisotropy and spin polarization matters in interpreting measurements. In ultraperipheral heavy-ion collisions the electromagnetic fields provide nearly real photons whose transverse momenta and polarizations are correlated with collision geometry~\cite{Vortex84}. STAR measured a fourth harmonic of the relative azimuth between the pair momentum and the lepton momentum difference in gold collisions~\cite{VortexSTAR}. CMS measured the fiducial dielectron cross section and differential distributions in lead collisions~\cite{Vortex99}. These measurements probe the momentum distribution of the pair. Laser-plasma studies have also investigated the effect of photon polarization on the yield~\cite{Vortex116}. Proposed detection schemes exploit differences in the acceleration of positrons from competing processes~\cite{VortexLaser} or the deflection of positrons by collective fields~\cite{He2026}.

For spin transfer in the linear reaction one can supply circular polarization directly~\cite{Vortex114} or through an earlier Compton scattering~\cite{ZhaoCascade}. In the scheme of Dou \textit{et al.}~\cite{Dou2026}, for example, a linearly polarized driver gives rise to circularly polarized photons in the pair-producing collision. In nonlinear Breit--Wheeler production a strong background enters the pair-production amplitude itself~\cite{Vortex115}, opening further possibilities for producing leptons with orbital angular momentum~\cite{Vortex28}. We consider the vacuum reaction and impose linear polarization on each momentum component of the two photons that annihilate.

Bu \textit{et al.}~\cite{Vortex26} showed that vortex photons can produce strongly spin-polarized leptons in the linear Breit--Wheeler process. They resolved both incoming photons and both outgoing leptons in cylindrical modes. In their convention the photon projections $j_1,j_2$ and the lepton orbital labels $l_1,l_2$ obey $j_1+j_2=l_1-l_2+\Delta$, where $\Delta=0,\pm1$ depends on the spin channel [their Eq.~(6)]. For opposite photon helicities and a selected electron orbital mode, one electron spin projection can dominate over the full range of polar angles [their Figs.~2(c) and 2(d)]. Projection onto an outgoing mode combines amplitudes at different lepton azimuths. An analogous sum occurs in off-axis $e^-e^+\to\gamma\gamma$ with a vortex electron and two outgoing vortex photons~\cite{Vortex41}. In backward Compton scattering with two outgoing vortex modes, a sum over reflected configurations likewise appears inside a radial integral~\cite{Vortex83}. Here the detector resolves momenta, and the coherent sum runs over photon pairs leading to each of those momenta.

We isolate a change of the incident phase to which the usual two-path interferometer is insensitive. We shift both photon angular momentum projections, measured along the same axis, by the same integer. For two equal-radius rings this gives the two paths identical phase increments. Thus even the ideal two-path mechanism that controls spin in lepton annihilation~\cite{Vortex117} cannot resolve this shift. A finite radial spectrum admits incident pairs with unequal radii. We show how their phases enter different angular moments of the spin-triplet amplitude, how the ensuing interference distinguishes the two parallel-spin outcomes, and how much of the imbalance survives integration over the outgoing directions. By varying the polarization texture, the coherence between azimuthal sectors and the transverse offset separately, we identify which parts of the incident state control the sign and the size of the polarization.

\section{Colliding photon states and spin measurements}\label{sec:states}
For $\gamma(k_1)+\gamma(k_2)\to e^-(p_-)+e^+(p_+)$, set $q_t=p_--k_1$, $q_u=p_--k_2$, $t=q_t^2$ and $u=q_u^2$. We use $\hbar=c=1$.

\begin{figure}[t]
\includegraphics[width=\columnwidth]{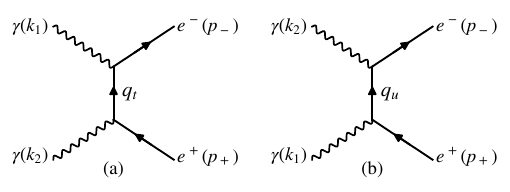}
\caption{Tree-level Breit--Wheeler diagrams with electron exchange in the (a) $t$ and (b) $u$ channels. The internal momenta follow the fermion arrows.}\label{fig:diagrams}
\end{figure}

The two diagrams in Fig.~\ref{fig:diagrams} give the amplitude
\begin{equation}
\begin{aligned}
\mathcal M=-e^2\bar u(p_-)\bigg[&
 \slashed\epsilon_1\frac{\slashed q_t+m_e}{t-m_e^2+\ii0}\slashed\epsilon_2\\
 &+\slashed\epsilon_2\frac{\slashed q_u+m_e}{u-m_e^2+\ii0}\slashed\epsilon_1
 \bigg]v(p_+).
\end{aligned}\label{eq:born}
\end{equation}
We use the four outgoing spin components of $-\mathcal M/e^2$ as a column $g_{\lambda_1\lambda_2}$ for photon helicities $\lambda_i=\pm1$. This removes a common factor from the coherent integral. We restore $e^4$ in the probability. The two terms must first be added for each incident momentum pair. Only their sum can be evaluated with an arbitrary transverse representative of the photon polarization, a freedom we use in boosting to the pair rest frame.

Let $\kappa=|\bm k_\perp|$ and $\phi_i$ denote the transverse momentum magnitude and the laboratory azimuth of photon $i$. The two packets occupy opposite half-spaces $s_i k_z>0$, with $s_1=1$ and $s_2=-1$. In the invariant measure $[\dd k]=\dd^3k/[(2\pi)^3 2\omega]$, $\omega=|\bm k|$, their mode functions are
\begin{equation}
\begin{aligned}
 f_{i\lambda}(\bm k)&=G_i(\bm k)c_{i\lambda}
 \exp[\ii(\mu_{i,z}+\eta_i s_i\lambda)\phi_i],\\
 G_i(\bm k)&=\mathcal N_i\Theta(s_i k_z)
 \exp\!\bigg[-\frac{(\kappa-\kappa_0)^2}{4\sigma_\perp^2}
 -\frac{(k_z-s_i k_{z,0})^2}{4\sigma_z^2}\bigg].
\end{aligned}\label{eq:packet}
\end{equation}
Here $\kappa_0=\omega_0\sin\thetakzero$, $k_{z,0}=\omega_0\cos\thetakzero$, and the cone half-angle $\thetakzero$ is measured from each beam's own direction. The width parameters are $w_\perp=\sigma_\perp/\kappa_0$ and $w_z=\sigma_z/k_{z,0}$. The two Gaussian factors also occur in the Bessel pulses of Yang and Jacob~\cite{VortexPulse}. Here we normalize each packet on its own half-space with the invariant measure, $\int[\dd k]G_i^2=1$ and $\sum_\lambda|c_{i\lambda}|^2=1$. Thus
\begin{equation}
 \ket{\mathrm{in}}=a^\dagger[f_1]a^\dagger[f_2]\ket0,\quad
 a^\dagger[f_i]=\sum_\lambda\int[\dd k] f_{i\lambda}a^\dagger_\lambda(\bm k)
\end{equation}
is normalized because the modes are orthogonal. The creation operators implement Bose symmetry. Both photon attachments are already included in Eq.~(\ref{eq:born}).

In the spherical basis of each laboratory momentum we use $\bm\epsilon_\lambda=(-\lambda\bm e_\theta-\ii\bm e_\phi)/\sqrt2$. We compare two continuations of a given Jones vector around a cone. For fixed total angular momentum projection (FT), $\eta_i=0$ and both helicities have $J_z=m_{i,z}=\mu_{i,z}$. For the continuation of uniform paraxial polarization (UP), $\eta_i=1$ and $\mu_{i,z}=\ell_{i,z}$ is a scalar winding label. The helicity components then have projections $\ell_{i,z}+s_i\lambda$. These assignments follow by rotating the spherical basis together with the momentum. In UP the additional phases compensate the rotation of the basis in the paraxial limit about either pole. At finite angles transversality also ties the component along the beam axis to the transverse components~\cite{Vortex59}. Neither label alone specifies a pure orbital angular momentum of the nonparaxial photon.

The distinction between holding $m$ and holding $m-\lambda$ fixed for a forward beam also arises when averaging over helicities~\cite{Vortex07}. Here the two helicities are combined coherently. For example, the paraxial superpositions in Eqs.~(23) and (24) of Schulz \textit{et al.}~\cite{VortexRad} have a common orbital label, as in UP. Their radial and azimuthal combinations [Eqs.~(29) and (30)] pair opposite helicities with opposite windings at $m=0$, a special case of FT. Coherent helicity combinations in a Bessel basis have also been used to study the spin of photoelectrons from krypton~\cite{VortexAtom}. In GaAs the spin polarization induced by twisted light also depends on the target area sampled around the beam axis~\cite{VortexGaAs}. The distinction between a transverse pattern in real space and polarization on a momentum cone becomes particularly important for nonparaxial vector beams~\cite{VortexRad2}.

\begin{figure*}[t]
\includegraphics[width=\textwidth]{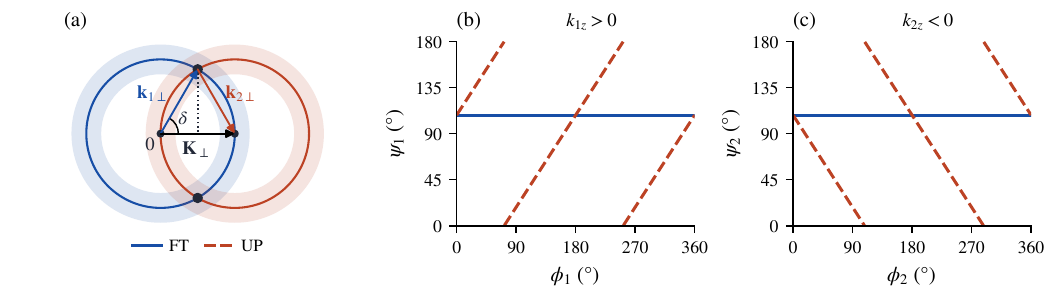}
\caption{(a) Transverse momentum conservation in the plane of $\bm k_{1\perp}$. The circles are centered at zero and $\bm K_\perp$. The arrows at the upper solution add to $\bm K_\perp$, and the bands show $\kappa_0\pm\sigma_\perp$ for each radius. Here $\Delta\mu_z=0$ and the common label $h$ multiplies $\phi_1+\phi_2$ in the phase. The two ideal solutions make angles $\pm\delta$ with $\bm K_\perp$. (b,c) Linear polarization angles measured from $\bm e_\phi$ toward $\bm e_\theta$ modulo $180^\circ$ for the two beams at $\thetakzero=30^\circ$. Both preparations use the same Jones coefficients. Shifting the two winding factors together leaves these curves unchanged.}\label{fig:geometry}
\end{figure*}

For linear polarization write $c_{i,\pm}=\exp[\ii(\xi_i\pm\chi_i)]/\sqrt2$. Apart from the scalar winding and a constant phase, the unit polarization vector is
\begin{equation}
 \bm e_i=-\sin\psi_i\,\bm e_\theta-\cos\psi_i\,\bm e_\phi,\qquad
 \psi_i=\chi_i+\eta_i s_i\phi_i .
 \label{eq:pol}
\end{equation}
Figure~\ref{fig:geometry} shows how the directions differ for the same Jones coefficients. Linear polarization here is a property of each momentum component. It imposes neither a uniform polarization in position space nor a condition of vanishing local optical chirality.

We refer the two azimuthal labels to the laboratory $z$ axis and use
\begin{equation}
 h=\tfrac12(\mu_{1,z}+\mu_{2,z}),\qquad
 \Delta\mu_z=\mu_{1,z}-\mu_{2,z}.
 \label{eq:h}
\end{equation}
We take coincident packet centers and set $\Delta\mu_z=0$ in our principal configuration B. Both photons have the same Jones coefficients, $c_+=1/\sqrt2$ and $c_-\simeq-0.569776+0.418754\ii$. We retain this choice from an ideal-ring UP configuration with destructive interference in the triplet channels, without tuning it for single-spin polarization in FT.

Write $Q=k_1+k_2=p_-+p_+$, $s=Q^2$, $M=\sqrt{s}$ and $\bm K_\perp=\bm Q_\perp$. In the rest frame of $Q$, reached by a rotation-free boost, the photons have directions $\pm\nh$ and the leptons have velocities $\pm\beta\tht$, with $\beta=\sqrt{1-4m_e^2/M^2}$. The electron direction $\tht$ has angles $(\thetaf,\phi_f)$. We fix $x$ along the reference transverse momentum, keeping the same laboratory axes for all boosts. The reference event has
\begin{equation}
\begin{aligned}
 \refq&=(2\omega_0,2\kappa_0\cos\delta,0,0),\\
 \omega_0&=\frac{m_e}{\sqrt{1-\beta_{\rm ref}^2}
 \sqrt{1-\sin^2\thetakzero\cos^2\delta}} .
\end{aligned}\label{eq:ref}
\end{equation}
In B we take $\beta_{\rm ref}=0.85$, $\thetakzero=30^\circ$ and $\delta=60^\circ$. This gives $\omega_0=1.00185\MeV$, $M_{\rm ref}=1.94007\MeV$ and $K_{\perp,\rm ref}=0.50093\MeV$. Unless varied explicitly, $w_\perp=w_z=w=0.20$. The corresponding inverse transverse width is about $1970\,\mathrm{fm}$. This example requires coherent illumination over a broad cone at MeV energies.

Only incident components compatible with the same measured final state interfere~\cite{Vortex136}. At fixed outgoing momenta the conservation constraint leaves a sphere of incident directions. The reduced packet amplitude is
\begin{equation}
 A(Q,\tht)=\int\frac{\dd\Omega_{\nh}}{32\pi^2}
 \sum_{\lambda_1,\lambda_2}f_{1\lambda_1}f_{2\lambda_2}
 g_{\lambda_1\lambda_2} .
 \label{eq:amp}
\end{equation}
We evaluate the packets at the laboratory momenta obtained by boosting $(M/2)(1,\pm\nh)$ and transform the polarization four-vectors to the pair frame. Both canonical spins are analyzed along the same axes in that frame. We refer to the spin states obtained from rest by rotation-free boosts to the individual lepton momenta. The order is $(\uu,\uparrow\downarrow,\downarrow\uparrow,\dn)$ with the electron first. Longitudinal polarization denotes spin along $z$, even for a lepton traveling transverse to that axis.

Different final momenta are orthogonal. We integrate their response matrices over the acceptance $\mathcal B$,
\begin{equation}
 \begin{aligned}
 R&=e^4 AA^\dagger,& D&=\Tr R,\\
 \RB&=\int_{\mathcal B}R\,[\dd p_-][\dd p_+],&
 \PB&=\Tr\RB .\end{aligned}
 \label{eq:response}
\end{equation}
The lepton measures use the respective on-shell energies. While $D$ has units of energy to the power $-4$, $\PB$ is the dimensionless probability per incident photon pair. The diagonal elements of $\RB$ are the spin-resolved probabilities. With $Z_-=\sigma_z\otimes I_2$ and $Z_+=I_2\otimes\sigma_z$, we define
\begin{equation}
 L_z^\mp=\Tr(Z_\mp R),\qquad
 P_z^\mp(\mathcal B)=\frac{\Tr(Z_\mp\RB)}{\PB}
 \equiv\frac{L_{z,\mathcal B}^\mp}{\PB}.
 \label{eq:obs}
\end{equation}
The separation of one-spin expectations from two-spin correlations is the usual Pauli decomposition of a pair density matrix, also used for $\gamma\gamma\to t\bar t$~\cite{Vortex113}. At a single momentum point $P_z^\mp=L_z^\mp/D$. Integrating $L_z^\mp$ before dividing by the probability gives each direction its physical weight.

\begin{figure*}[t]
\includegraphics[width=\textwidth]{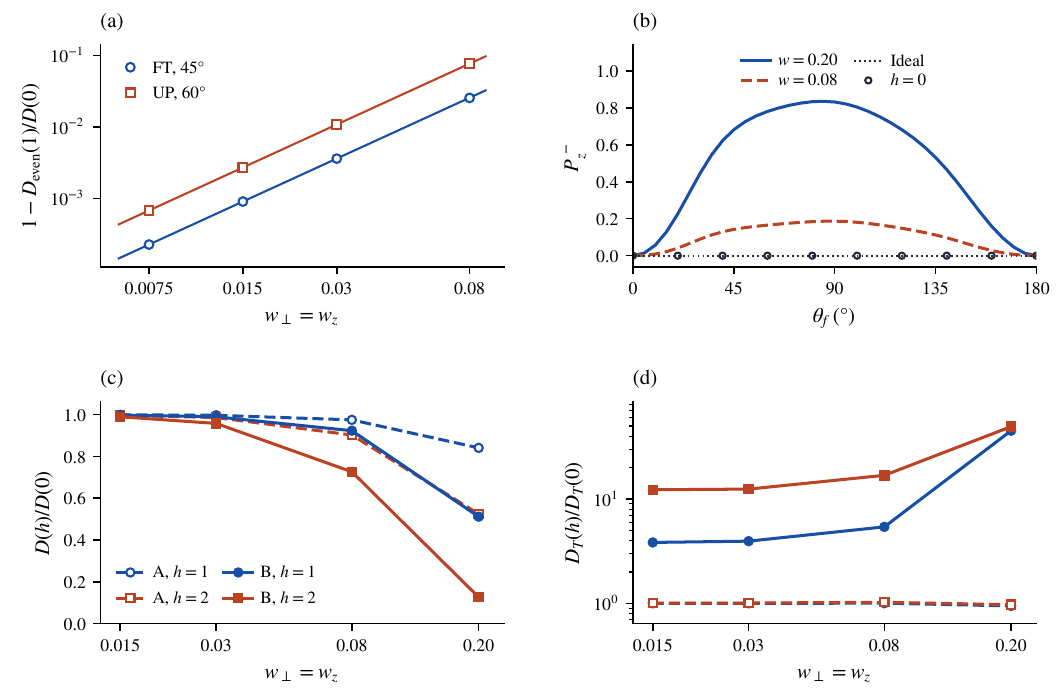}
\caption{Dependence on spectral width at $Q=\refq$. (a) Fractional loss of spin-summed density for $|h|=1$ at $\tht=\hat{\bm y}$. The symbols show A (FT, $\thetakzero=25^\circ$, $\delta=45^\circ$, $\Delta\mu_z=2$) and B (UP, $30^\circ$, $60^\circ$, $0$). Lines give the narrow-width limit $4w^2\tan^2\delta$. (b) Electron polarization for B with FT, $\phi_f=270^\circ$, $h=1$ and $w=0.08,0.20$. The ideal result coincides with the $h=0$ packet result (circles, $w=0.20$). (c,d) Spin sum and triplet density relative to $h=0$ at each width, for the configurations and direction of (a). Dashed lines with open symbols denote A and solid lines with filled symbols denote B. Lines in (c,d) guide the eye.}\label{fig:width}
\end{figure*}

\section{Angular momentum dependence\texorpdfstring{\\}{ }of the spin amplitudes}\label{sec:mech}
\subsection{From two momentum pairs to a radial spectrum}
For two ideal rings of radius $\kappa_0$ and $0<K_\perp<2\kappa_0$, the two solutions have $\phi_1=\phi_K\pm\delta$ and $\phi_2=\phi_K\mp\delta$, where $\phi_K$ is the azimuth of $\bm K_\perp$ and $\cos\delta=K_\perp/(2\kappa_0)$~\cite{Vortex05,Vortex07}. Their scalar azimuthal factors are
\begin{equation}
 \exp[\ii(2h\phi_K\pm\Delta\mu_z\delta)] .
 \label{eq:roots}
\end{equation}
This is the equal-radius limit of the two-root amplitude in Eq.~(26) of Ref.~\cite{Vortex07}. With both projections referred to our $+z$ axis, the two paths carry opposite phases $\pm(\mu_{1,z}\delta_1-\mu_{2,z}\delta_2)$ relative to the common azimuthal factor. Here $\delta_i$ are the unsigned angles between the transverse momenta and $\bm K_\perp$. Equal radii set $\delta_1=\delta_2=\delta$. The remaining helicity phases in Eq.~(\ref{eq:packet}) are independent of $h$. At fixed $\Delta\mu_z$, adding an integer to both projections multiplies every spin component by the same phase. This holds for the two separated roots. The on-axis continuum, the merging of the roots and coherent projections across distinct outgoing momenta require separate treatments. For $\Delta\mu_z=0$ the weights of both real polarization kernels can be chosen real, so the ideal pair has zero single-spin polarization, as shown below.

For finite packets let $\bm k_{1,2\perp}=\bm K_\perp/2\pm\bm d$. Denote the components of $\bm d$ along $\bm K_\perp$ and $\hat{\bm z}\times\bm K_\perp$ by $d_x,d_y$ in this geometric construction only. With $\Sigma=\phi_1+\phi_2-2\phi_K$,
\begin{equation}
\begin{aligned}
 \kappa_1^2-\kappa_2^2&=2K_\perp d_x,\\
 \exp(\ii\Sigma)&=\frac{K_\perp^2/4-d_x^2+d_y^2-2\ii d_xd_y}
 {\kappa_1\kappa_2}.
\end{aligned}\label{eq:sigma}
\end{equation}
The coherent integral over two radii already occurs for monochromatic Bessel packets [Eq.~(29) of Ref.~\cite{Vortex07}]. Its consequence here is particularly simple. The ideal roots have $d_x=0$. The overlap of the two shaded annuli in Fig.~\ref{fig:geometry}(a) includes nonzero $d_x$ of either sign. Momentum conservation still fixes $Q$, but no longer fixes $\Sigma$. The factor $\exp(\ii h\Sigma)$ now stays inside the integral.

To quantify the effect of shifting the two projections, we first average the spin-summed density over opposite shifts from $h=0$, $D_{\rm even}(h)=[D(h)+D(-h)]/2$. We let both widths tend to zero at fixed positive $w_z/w_\perp$ and fixed $h$. For separated roots and a nonzero leading density at $\refq$, we find
\begin{equation}
 1-\frac{D_{\rm even}(h)}{D(0)}
 =4h^2w_\perp^2\tan^2\delta+O(w_\perp^4).
 \label{eq:narrow}
\end{equation}
The coefficient comes from the variance of $\Sigma$ in the amplitude integral (Appendix~\ref{app:phase}). Figure~\ref{fig:width}(a) tests the result at $\tht=\hat{\bm y}$. Alongside B with UP we use configuration A with FT, $\thetakzero=25^\circ$, $\delta=45^\circ$, the same $\beta_{\rm ref}$, $\omega_0=1.01649\MeV$, $\Delta\mu_z=2$ and Jones vectors $(1,\mp\ii)/\sqrt2$ for beams 1 and 2, respectively. At $w=0.0075$ the losses divided by $w^2$ are 12.0003 for B and 3.9998 for A. The angular separation of the roots thus sets the leading sensitivity to a common shift. The longitudinal width drops out at this order because the radial imbalance changes the two photon energies oppositely. The expansion applies to the spin sum at fixed final momenta.

\subsection{Interference of transverse triplet amplitudes}
Figure~\ref{fig:width}(b) illustrates the spin response that accompanies the change of spectral phase. At $\thetaf=85^\circ$ on this cut, increasing $w$ from 0.08 to 0.20 raises $P_z^-$ from 0.186 to 0.836. At zero common projection it remains zero. To identify the amplitudes responsible for this difference, we resolve the spins into the singlet and three Cartesian triplets,
\begin{equation}
\begin{aligned}
 \ket S&=(\ket{\uparrow\downarrow}-\ket{\downarrow\uparrow})/\sqrt2,\\
 \ket{T_x}&=(-\ket{\uu}+\ket{\dn})/\sqrt2,\\
 \ket{T_y}&=\ii(\ket{\uu}+\ket{\dn})/\sqrt2,\\
 \ket{T_z}&=(\ket{\uparrow\downarrow}+\ket{\downarrow\uparrow})/\sqrt2 .
\end{aligned}\label{eq:basis}
\end{equation}
Let $\bm a,\bm b$ be the real transverse polarization vectors in the pair rest frame, after removing constant Jones phases. Write $r=2m_e/M=\sqrt{1-\beta^2}$ and $c=\nh\cdot\tht$. The two diagrams give, up to a common phase,
\begin{equation}
\begin{aligned}
 g_S&=\frac{2\sqrt2\,\ii r}{1-\beta^2c^2}\,
             \nh\cdot(\bm a\times\bm b),\\
 \bm g_T&=\frac{2\sqrt2\,\beta}{1-\beta^2c^2}
 [\bm V-(1-r)(\tht\cdot\bm V)\tht],\\
 \bm V&=(\bm a\cdot\tht)\bm b+(\bm b\cdot\tht)\bm a
       +(\bm a\cdot\bm b)c\nh .
\end{aligned}\label{eq:kernel}
\end{equation}
The mass dependence of the triplet amounts to a factor $r$ on the component of $\bm V$ along the electron direction. The singlet is imaginary and every triplet component is real. As a result the spin coefficient matrix times its adjoint is proportional to the identity (Appendix~\ref{app:spin}). This gives the plane-wave zero of Refs.~\cite{Vortex112,Vortex107} directly at the amplitude level, in any common spin basis. The same argument applies to a coherent sum with real weights, even if $\bm a$ and $\bm b$ vary with momentum.

\begin{figure*}[t]
\includegraphics[width=\textwidth]{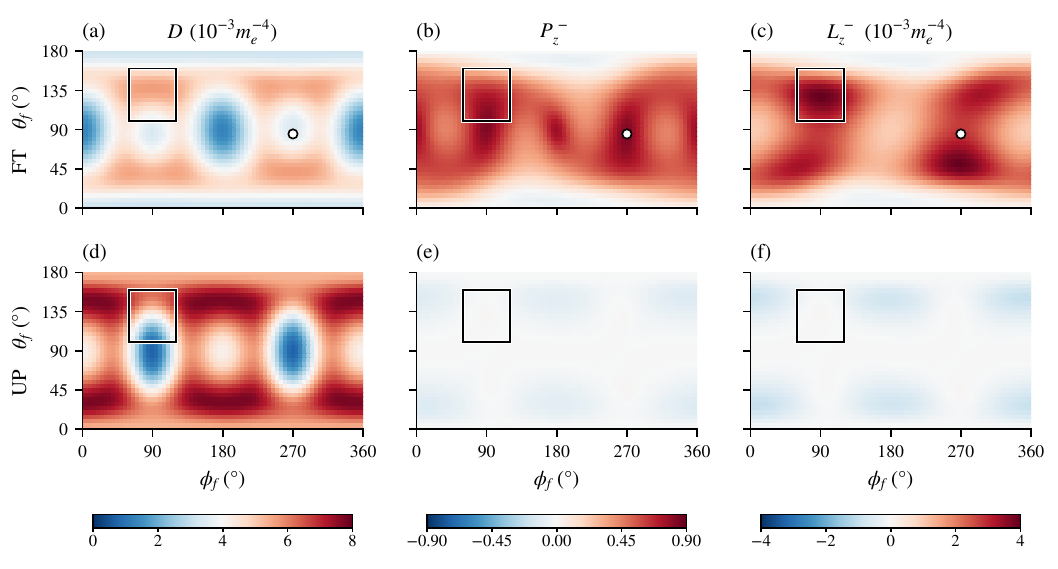}
\caption{Angular distribution of the electron at $Q=\refq$ for B with $h=1$, $w=0.20$. The upper row shows FT and the lower row UP. Each column uses a common scale for the two preparations. Blue denotes low density in (a,d) and negative spin response in (b,c,e,f). Circles mark the largest FT polarization on the $5^\circ$ grid. The rectangles delimit the window $W$ used for finite acceptance.}\label{fig:angular}
\end{figure*}

For $\Delta\mu_z=0$ and coincident centers, remove the common phase $2h\phi_K$ and absorb the real envelopes into $\dd\nu=G_1G_2\,\dd\Omega_{\nh}/(32\pi^2)$. The components of $A$ in Eq.~(\ref{eq:basis}) are then $u_S=\int\dd\nu\,g_S\exp(\ii h\Sigma)$ and
\begin{equation}
\begin{aligned}
 \bm u_T&=\bm X+\ii\bm Y,\\
 \bm X&=\int\dd\nu\,\bm g_T\cos(h\Sigma),\\
 \bm Y&=\int\dd\nu\,\bm g_T\sin(h\Sigma).
\end{aligned}\label{eq:moments}
\end{equation}
Define the densities $D_S=e^4|u_S|^2$, $D_{T_i}=e^4|u_{T_i}|^2$ and $D_T=\sum_iD_{T_i}$, with $D=D_S+D_T$. Figures~\ref{fig:width}(c) and \ref{fig:width}(d) show why the decrease of $D$ does not predict the response of an individual spin channel. At $w=0.20$ and $h=2$, A retains $52\%$ of the spin sum but $97\%$ of the triplet density at $h=0$. In B with UP only $13\%$ of the spin sum remains, while the triplet density grows by a factor of 49. The latter ratio has a small denominator. Near a cancellation of the triplet amplitude, a change of phase can be small on the scale of the dominant singlet and large on the scale of the residual triplet. To determine which parallel-spin outcome is favored we also need the relative phases within the triplet.

The two quadratures enter the parallel-spin amplitudes through
\begin{equation}
 A_{\uu}=\frac{-u_{T_x}+\ii u_{T_y}}{\sqrt2},\qquad
 A_{\dn}=\frac{u_{T_x}+\ii u_{T_y}}{\sqrt2}.
\end{equation}
Taking the spin differences gives
\begin{equation}
\begin{aligned}
 \frac{L_z^\mp}{2e^4}&=\Imag(u_{T_x}^*u_{T_y})
                \ \pm\Real(u_S^*u_{T_z}),\\
 \Imag(u_{T_x}^*u_{T_y})&=(\bm X\times\bm Y)_z .
\end{aligned}\label{eq:interf}
\end{equation}
The upper sign refers to the electron. The singlet interferes with $T_z$ in the antiparallel states, giving opposite contributions to the two polarizations. The transverse triplets contribute equally to both. In particular,
\begin{equation}
 \mathcal P_{\uu}-\mathcal P_{\dn}
 =\tfrac12(L_{z,\mathcal B}^-+L_{z,\mathcal B}^+).
 \label{eq:parallel}
\end{equation}

The cross product in Eq.~(\ref{eq:interf}) identifies two ingredients of the signal. A spread in $\Sigma$ allows a nonzero sine moment. If the transverse part of $\bm g_T$ pointed along a single line throughout the spectrum, the two moments would still be collinear. The dependence of the polarization vectors and the exchange propagators on the incident momenta determines which directions contribute to each moment. In particular, the two lobes of opposite $\Sigma$ can cancel in one triplet component and add in another. An incoherent momentum average omits precisely the interference between those contributions.

Reversing $h$ changes the sign of $\bm Y$ and leaves $\bm X$ unchanged. Including the singlet gives the spin relation
\begin{equation}
 R(-h)=U R(h)^* U^\dagger,\qquad U=\sigma_y\otimes\sigma_y .
 \label{eq:flip}
\end{equation}
The yield is even in $h$, as are the two-spin correlations $T_{ij}=\Tr[(\sigma_i\otimes\sigma_j)R]/D$. Both single-spin vectors are odd. These statements survive integration with the same spin-independent acceptance. The relation follows from complex conjugation of the incident weights at tree level. It determines the sign change but leaves the size of the signal and the relative orientation of the two lepton polarizations to the dynamics.

\begin{figure*}[t]
\includegraphics[width=\textwidth]{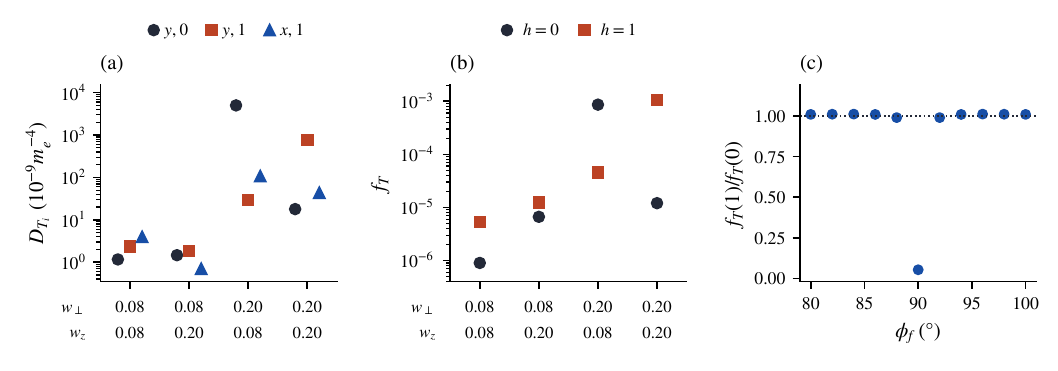}
\caption{Separate variation of transverse and longitudinal widths for B with UP at $\refq$. (a) Transverse triplet densities at $\tht=\hat{\bm y}$, with legend entries $(i,h)$. The $x$ component at zero winding vanishes by symmetry. (b) Triplet fraction $f_T=D_T/D$ at the same direction. (c) Ratio of triplet fractions on the equator for $(w_\perp,w_z)=(0.20,0.08)$, sampled every $2^\circ$. The dotted line marks equal fractions.}\label{fig:widths}
\end{figure*}
\section{Polarization and pair yield in finite acceptance}\label{sec:results}
\subsection{Angular distribution at fixed pair momentum}

To see which events contribute most to the net polarization, compare the upper and lower rows in Fig.~\ref{fig:angular}. For B with FT the largest $P_z^-$ on the $5^\circ$ grid is $83.56\%$ at $(\thetaf,\phi_f)=(85^\circ,270^\circ)$. The density there is $0.00350\,m_e^{-4}$, about $62\%$ of the grid maximum. Moving toward the beam axis along the same meridian, the polarization falls to $72.5\%$ at $50^\circ$, but the density rises to $97\%$ of its maximum. The latter direction thus contributes more net spin per unit phase space.

At the FT grid maximum of $P_z^-$, the reduced amplitudes in units of $m_e^{-2}$ are, up to a common phase,
\begin{equation}
\begin{aligned}
 (u_S,u_{T_x})&\simeq(0.15972\ii,\,0.32597\ii),\\
 (u_{T_y},u_{T_z})&\simeq(-0.53271,\,-0.00978).
\end{aligned}\label{eq:point}
\end{equation}
At the same direction for $w=0.08$, the pair of transverse amplitudes is $(0.07173\ii,-0.70058)$ in the same units. Broadening the spectra more than quadruples the sine moment in $T_x$ while reducing the cosine moment in $T_y$. This brings their magnitudes closer together. The quarter-cycle phase difference between $T_x$ and $T_y$ follows from the symmetry of the two beams on the plane $t_x=0$. A rotation by $\pi$ about $x$ followed by exchange of the beams reverses $\Sigma$. Pairing the incident directions related by this operation leaves only the sine moment of $g_{T_x}$ and the cosine moments of $g_{T_y}$ and $g_{T_z}$ (Appendix~\ref{app:spin}). With $25.6\%$ and $68.3\%$ of the density in the two transverse components, their interference accounts for the entire polarization at this point. Away from this plane the two lepton polarizations can differ. At $(140^\circ,100^\circ)$ they are 0.6090 and 0.6176 for the electron and positron, respectively.

The same scalar phase with UP gives a markedly different angular distribution. The peak density rises from $5.68$ to $7.81$ in units of $10^{-3}m_e^{-4}$, but $P_z^-$ now ranges from $-0.121$ to $0.010$ on the grid. At the direction of Eq.~(\ref{eq:point}), UP gives $m_e^2(u_{T_x},u_{T_y})\simeq(0.00286\ii,0.00596)$. The relative phase again has magnitude $\pi/2$. The reversal of the interference sign and the small size of both amplitudes explain the weak response there. In Eq.~(\ref{eq:kernel}), rotating the polarization around the cone changes the factors $\bm a\cdot\tht$ and $\bm b\cdot\tht$ separately. It can therefore change which incident regions add coherently in each transverse component even though the scalar envelope is fixed.

\begin{figure*}[t]
\includegraphics[width=\textwidth]{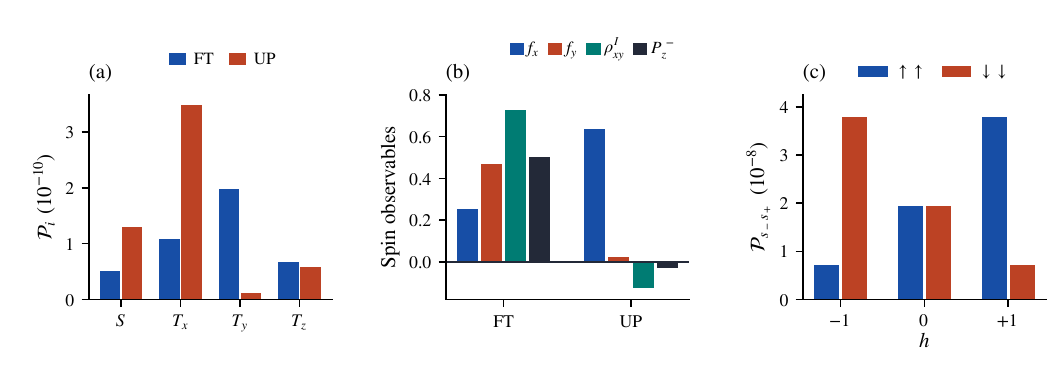}
\caption{Spin-resolved probabilities for B with $w=0.20$ and full relative solid angle. (a) Absolute channel probabilities and (b) transverse triplet fractions, normalized interference and electron polarization for FT and UP at $h=1$, $q=0.5$. (c) Parallel-spin probabilities for FT at $q=2$. Each comparison uses a common integration grid.}\label{fig:spin}
\end{figure*}

The near cancellation in UP also allows us to distinguish the roles of the two spectral widths. At fixed $Q$ the photon energies constrain the longitudinal momenta once the radii are specified. Restricting $k_z$ changes the weights of the radii in the cosine and sine moments, even at unchanged $w_\perp$. Figure~\ref{fig:widths} isolates this effect at $\tht=\hat{\bm y}$. For $w_\perp=0.20$ and $w_z=0.08$, changing $h$ from 0 to 1 reduces $D_{T_y}$ from $5.01\times10^{-6}$ to $2.96\times10^{-8}$ in units of $m_e^{-4}$. The newly allowed $T_x$ contribution of $1.08\times10^{-7}$ compensates only a small part of this loss. The triplet fraction falls by a factor of 19. With $w_z=0.20$ the cancellation is strongest at zero winding instead, and the same shift raises the fraction from $1.20\times10^{-5}$ to $1.06\times10^{-3}$.

The angular extent of the suppression matters. For the narrower longitudinal spectrum the ratio in Fig.~\ref{fig:widths}(c) is 0.053 at $90^\circ$ but already 0.990 at $88^\circ$ and $92^\circ$. Integrating $D_T$ and $D$ separately over the sphere at $\refq$ gives fractions of 0.764 and 0.765 at $h=0$ and 1. A large relative change of a nearly canceled channel in a particular direction can coexist with almost no change of its angular average.

\begin{table*}[t]
\caption{Probability per pair, electron spin difference and lepton polarizations for B with FT, $h=1$, $\omega_0=1.00185\MeV$, $\thetakzero=30^\circ$, $\delta=60^\circ$ and $w=0.20$. The integration uses seventh order in the four bin variables. The symbol $4\pi$ applies to the relative direction only.}\label{tab:yield}
\begin{ruledtabular}
\begin{tabular}{cccccc}
$q$ & Relative angles & $\PB$ & $L_{z,\mathcal B}^-$ & $P_z^-$ (\%) & $P_z^+$ (\%)\\
\hline
1.5 & $W$ & $1.815\times10^{-9}$ & $1.168\times10^{-9}$ & $64.39$ & $64.39$ \\
1.5 & $W\cup\bar W$ & $3.630\times10^{-9}$ & $2.337\times10^{-9}$ & $64.39$ & $64.39$ \\
1.5 & $4\pi$ & $2.398\times10^{-8}$ & $1.240\times10^{-8}$ & $51.71$ & $51.71$ \\
2 & $4\pi$ & $5.849\times10^{-8}$ & $3.079\times10^{-8}$ & $52.64$ & $52.64$ \\

\end{tabular}
\end{ruledtabular}
\end{table*}

\subsection{Spin channels in finite angular windows}
To obtain a probability per incident photon pair we now allow $Q$ to vary. We center a rectangular bin in $(M,Q_x,Q_y,Q_z)$ on the reference event. A dimensionless parameter $q$ scales all four half-widths,
\begin{equation}
 (a_M,a_x,a_y,a_z)=
 q\left(\sqrt{\sigma_\perp^2+\sigma_z^2},\sigma_\perp,\sigma_\perp,\sigma_z\right).
 \label{eq:box}
\end{equation}
For B at $w=0.20$ and $q=2$ we obtain $a_M=0.40074\MeV$, $a_x=a_y=0.20037\MeV$ and $a_z=0.34705\MeV$. At $q=1.5$ the corresponding half-widths are $0.30056$, $0.15028$ and $0.26029\MeV$. The lepton speed varies across the bin. For the relative direction we use the window
\begin{equation}
 W:\quad 100^\circ\le\thetaf\le160^\circ,\quad
 60^\circ\le\phi_f\le120^\circ,
\end{equation}
its union with the antipodal window $\bar W$, or the full sphere. In all three cases the pair four-momentum remains restricted by Eq.~(\ref{eq:box}).

Under $\tht\to-\tht$, Eq.~(\ref{eq:kernel}) makes $g_S$ even and $\bm g_T$ odd. The incident integral preserves these parities. The two opposite directions therefore have equal density and interchange the electron and positron spin responses. Adding $\bar W$ doubles the probability and cancels the $S$--$T_z$ term. The $T_x$--$T_y$ term is even and can survive even full angular integration. In the present symmetric beams, a second cancellation already occurs within $W$. The beam exchange described above, combined with lepton exchange and Eq.~(\ref{eq:flip}), reflects $t_x$ while interchanging the two spin responses. Both $W$ and the total momentum bin are invariant under the corresponding changes of variables. This explains why adjoining $\bar W$ leaves the polarization unchanged here.

\begin{table*}[t]
\caption{Dependence on the common projection for B with FT, $q=2$ and full relative solid angle. The seven probabilities are in units of $10^{-8}$. All three rows use the same sixth-order grid with finer angular sampling than Table~\ref{tab:yield}. The positron polarization equals the electron polarization. The last column gives the spin correlation along the common axis.}\label{tab:spin}
\begin{ruledtabular}
\begin{tabular}{cccccccccc}
$h$ & $\PB$ & $\mathcal P_S$ & $\mathcal P_{T_x}$ & $\mathcal P_{T_y}$ & $\mathcal P_{T_z}$ & $\mathcal P_{\uu}$ & $\mathcal P_{\dn}$ & $P_z^-$ (\%) & $T_{zz}$\\
\hline
$-1$ & 5.8491 & 0.5846 & 1.8252 & 2.6750 & 0.7644 & 0.7107 & 3.7895 & $-52.64$ & $0.5388$ \\
$0$ & 8.5162 & 2.0508 & 1.1050 & 2.7923 & 2.5682 & 1.9486 & 1.9486 & $0$ & $-0.0847$ \\
$1$ & 5.8491 & 0.5846 & 1.8252 & 2.6750 & 0.7644 & 3.7895 & 0.7107 & $52.64$ & $0.5388$ \\

\end{tabular}
\end{ruledtabular}
\end{table*}
\begin{figure*}[t]
\includegraphics[width=\textwidth]{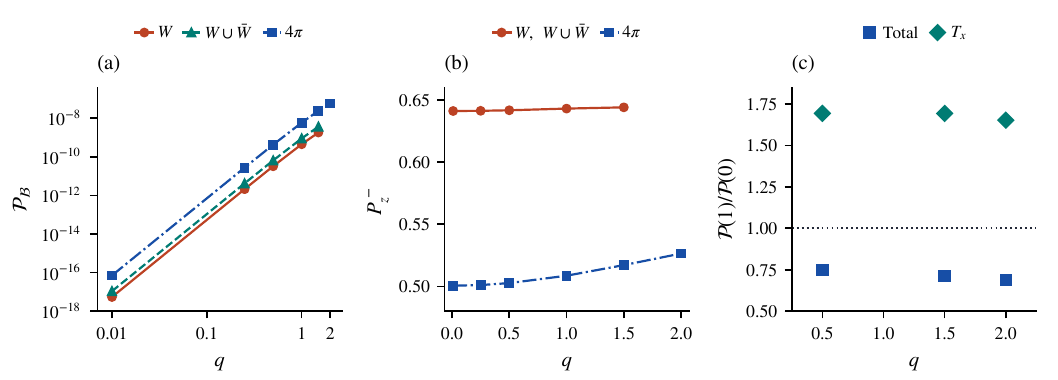}
\caption{FT pair yield and polarization as the four-momentum bin widens. (a) Probability per incident pair for $h=1$ on a logarithmic scale. (b) Electron polarization for the same bins. One curve represents $W$ and $W\cup\bar W$, which agree within numerical accuracy. Lines in (a,b) connect calculated points. Only the full sphere was evaluated at $q=2$. (c) Ratios of total and $T_x$ probabilities at $h=1$ to their respective $h=0$ values, with matched grids and full relative solid angle. The dotted line denotes equal probabilities.}\label{fig:accept}
\end{figure*}

For a quantitative comparison let $H_{ij}=\langle i|\RB|j\rangle$ in the basis~(\ref{eq:basis}), with $i,j=S,x,y,z$. Write $\mathcal P_{T_i}=H_{ii}$ for $i=x,y,z$, $f_i=H_{ii}/\PB$ and
\begin{equation}
 \rho_{xy}^I=\frac{\Imag H_{yx}}{\sqrt{H_{xx}H_{yy}}},\qquad
 \frac{P_z^-+P_z^+}{2}=2\sqrt{f_x f_y}\,\rho_{xy}^I .
 \label{eq:coherence}
\end{equation}
The signed interference $\rho_{xy}^I$ measures the imaginary part retained after integration. It is generally different from the sine of an averaged phase. Even perfect phase alignment gives little common polarization if either transverse amplitude is small. In Fig.~\ref{fig:spin}(b) the two fractions measure this balance, while $\rho_{xy}^I$ tracks the surviving interference.

Figures~\ref{fig:spin}(a) and \ref{fig:spin}(b) compare the two polarization textures over the full sphere at $q=0.5$. For FT, $f_x=0.254$ and $f_y=0.467$ combine with $\rho_{xy}^I=0.730$ to give $P_z^-=50.3\%$. For UP the $T_x$ fraction reaches 0.634, but only 0.022 remains in $T_y$ and $\rho_{xy}^I=-0.125$. The result is $-3.0\%$, despite a higher total probability ($5.50$ versus $4.23$ in units of $10^{-10}$). In absolute terms UP more than triples the $T_x$ yield while reducing the $T_y$ yield by a factor of 16. Changing the continuation at fixed Jones coefficients changes both the polarization texture and the composition in $J_z$.

\subsection{Reversing the polarization at finite yield}
The FT comparison in Fig.~\ref{fig:spin}(c) holds the polarization texture fixed. At $h=0$ the parallel-spin probabilities are equal. The individual spins are unpolarized, although $T_{zz}=-0.0847$ in the full angular bin at $q=2$. The rows of Table~\ref{tab:spin} separate two effects of changing the projections. Going from zero to $|h|=1$ reduces the total probability by $31.3\%$. Most of the loss comes from the singlet and $T_z$. The absolute $T_x$ probability increases by $65.2\%$, bringing it closer to the $T_y$ probability. In fact the sum of the parallel-spin probabilities grows from $3.90\times10^{-8}$ to $4.50\times10^{-8}$.

This $15.5\%$ gain in parallel events accompanies a drop in antiparallel events from $4.62\times10^{-8}$ to $1.35\times10^{-8}$. In the product basis the correlation is twice the fraction of parallel events minus one. It therefore changes sign and reaches 0.539. The redistribution alone would permit equal numbers of up and down pairs. Their difference isolates the imaginary off-diagonal element of the transverse triplet response.

Changing the sign of $h$ leaves all four singlet and triplet probabilities fixed. It changes the sign of $\rho_{xy}^I$, whose magnitude is 0.697. For $h=1$ the resulting parallel-spin ratio is
\begin{equation}
 \frac{\mathcal P_{\uu}}{\mathcal P_{\dn}}
 =\frac{\mathcal P_{T_x}+\mathcal P_{T_y}+2\Imag H_{yx}}
 {\mathcal P_{T_x}+\mathcal P_{T_y}-2\Imag H_{yx}}
 \simeq 5.33 .
\end{equation}
For $h=-1$ the ratio is inverted. The separate $T_x$ and $T_y$ probabilities depend on the choice of transverse axes. Their sum and the imbalance of spins measured along $z$ are invariant under a common rotation about that axis.

Table~\ref{tab:yield} and Fig.~\ref{fig:accept} show how much of this spin preference survives when the momentum selection is relaxed. At fixed $\refq$, integration over $W$ gives $P_z^-=0.6409$. At $q=1.5$ the same window gives $64.39\%$ with probability $1.815\times10^{-9}$. At this $q$, accepting all relative directions increases the probability by a factor of 13.2 to $2.398\times10^{-8}$ and retains $51.71\%$ polarization. The full-sphere value rises slightly as the bin expands to $q=2$, where $P_z^-=P_z^+=52.64\%$ and $\PB=5.849\times10^{-8}$. The positive contributions in Fig.~\ref{fig:angular}(c) thus persist over a finite range of invariant masses and boosts. The simultaneous suppression of the spin sum and enhancement of $T_x$ occurs at all three matched bin sizes in Fig.~\ref{fig:accept}(c).

\begin{figure*}[t]
\includegraphics[width=\textwidth]{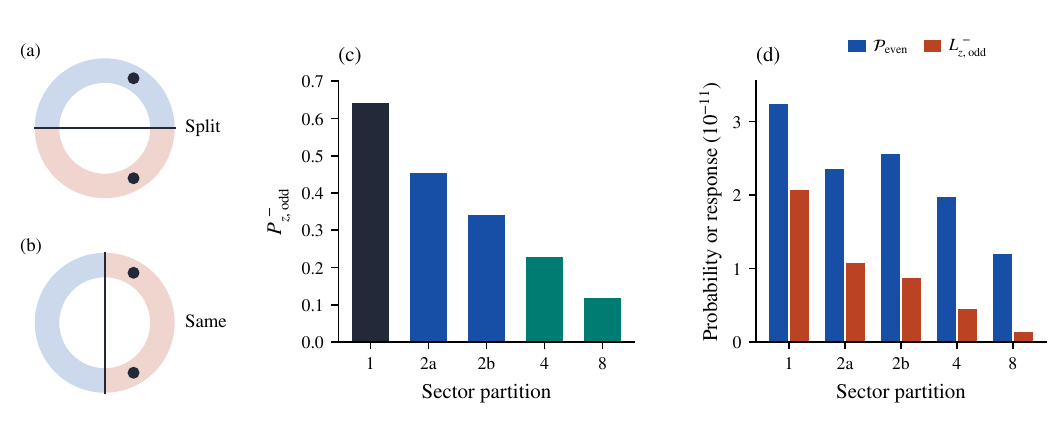}
\caption{Coherence between incident azimuths in B with FT, $w=0.20$, $q=0.5$ and window $W$. Dots mark the central incident azimuths $\pm60^\circ$ for either photon. Two equal sectors (a) separate or (b) retain the two central paths within a sector pair. (c) Odd electron polarization and (d) mean yield and odd spin difference. Labels 1, 2a, 2b, 4 and 8 distinguish the coherent beam and four partitions of each beam. The two partitions with two sectors differ only in orientation.}\label{fig:sectors}
\end{figure*}

\subsection{Coherence within the incident rings}

At $q=1.5$ the antipodal windows together contain $15.1\%$ of all accepted pairs but account for $18.8\%$ of the net spin difference. Even after excluding these windows the remaining events have about $49\%$ polarization, as follows by subtracting the second row of Table~\ref{tab:yield} from the third before forming the ratio. The signal is thus spread over a substantial part of the angular distribution. This angular average is over distinct final states. To test the role of interference within each of those states, we now vary the coherence of the incoming photons.

For comparisons in which the yields at opposite projections can differ, define the even and odd matrices and the corresponding yield observables by
\begin{equation}
\begin{aligned}
 R_{\rm e,o}&=\tfrac12[\RB(+1)\pm\RB(-1)],\\
 \mathcal P_{\rm even}&=\Tr R_{\rm e},\qquad
 A_{\mathcal P}=\Tr R_{\rm o}/\mathcal P_{\rm even}.
\end{aligned}\label{eq:odd}
\end{equation}
Here the arguments are values of $h$ and the upper sign denotes the even part. We use $L_{z,\rm odd}^-=\Tr(Z_-R_{\rm o})$ and $P_{z,\rm odd}^-=L_{z,\rm odd}^-/\mathcal P_{\rm even}$. Under the conditions of Eq.~(\ref{eq:flip}) these reduce to the spin difference and polarization at $h=1$.

To remove coherence selectively, we partition the laboratory azimuth of each incident photon into sectors. For each sector pair we restrict the integral in Eq.~(\ref{eq:amp}) to that pair, form the response, and sum these matrices over the sector pairs. Equivalently, each photon acquires an independent random phase in each sector, and we average over the phases after squaring the amplitude. This operation preserves the momentum populations and the local polarizations. It removes interference between distinct sectors and changes the spatial overlap and angular momentum content of the packets.

Figure~\ref{fig:sectors} compares two ways of dividing each ring in half. A boundary along $x$ separates the central directions and reduces the polarization from $64.15\%$ to $45.32\%$. A boundary along $y$ leaves the central paths coherent, yet the polarization falls to $34.10\%$. This second partition yields more pairs than the first, $2.56$ compared with $2.36$ in units of $10^{-11}$, but a smaller spin difference. The corresponding spin differences are $0.874$ and $1.070$ in the same units. Thus even the unnormalized spin signal is smaller when the central paths remain together. Keeping the two ideal paths together preserves neither the full sine moment nor its interference with the cosine moment. Four and eight equal sectors with a boundary at zero azimuth give $22.94\%$ and $11.92\%$, respectively. The strong orientation dependence at fixed sector number shows why counting sectors alone cannot quantify the relevant coherence.

\begin{figure*}[t]
\includegraphics[width=\textwidth]{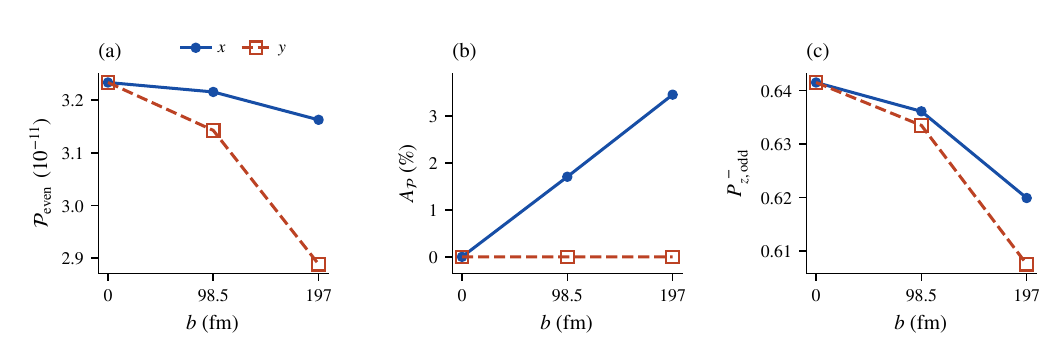}
\caption{Effect of a relative displacement along $x$ or $y$ for B with FT, $w=0.20$, $q=0.5$ and $W$. (a) Probability averaged over $h=\pm1$. (b) Fractional yield asymmetry on reversing $h$ at fixed displacement. (c) Odd electron spin response divided by the mean probability. Symbols correspond to $\kappa_0 b=0,0.25,0.50$.}\label{fig:offset}
\end{figure*}

\subsection{Displacement and relative angular momentum}

A displacement changes the incident phases while retaining full coherence. The Fourier phase associated with translation also enters scattering from a localized potential~\cite{Vortex111}. In twisted-neutron scattering, target localization can expose an incident-helicity asymmetry through interference of nuclear and electromagnetic amplitudes~\cite{Vortex123,Vortex124}. Here a relative translation changes the interference among incident photon pairs. Placing the packet centers at $\pm\bm b_\perp/2$ adds the factor $\exp(-\ii\bm d\cdot\bm b_\perp)$ in Eq.~(\ref{eq:amp}). At the reference momentum, translation along $x$ couples to the imbalance of the two radii, whereas translation along $y$ gives opposite phases even to the two ideal roots. In the finite bin these directions are fixed relative to the reference $\bm K_\perp$.

The distinction is visible in Fig.~\ref{fig:offset}. At $b=197\,\mathrm{fm}$ the displacement along $y$ reduces the mean yield by about $11\%$ and leaves the two signs of $h$ with almost identical yields. Along $x$ the mean yield changes by only $2.2\%$, but the fractional asymmetry reaches $3.45\%$. The corresponding normalized odd responses are 0.620 along $x$ and 0.608 along $y$. Reversing the displacement together with $h$ conjugates the full phase and restores the equality of the paired yields. The two nonzero distances, 98.5 and 197 fm, are one quarter and one half of $1/\kappa_0$ for these packets.

\begin{table}[b]
\caption{Odd correlations for configuration A with FT, $\Delta\mu_z=2$, $w=0.20$ and $q=0.5$. The window $V$ covers $70^\circ$ to $110^\circ$ in both $\thetaf$ and $\phi_f$, and $\bar V$ is its antipode. All rows use sixth order in the four bin variables.}\label{tab:relative}
\begin{ruledtabular}
\begin{tabular}{cccc}
Angles & $\mathcal P_{\rm even}$ & $T_{xz}^{\rm odd}$ & $T_{zx}^{\rm odd}$\\
\hline
$V$ & $4.157\times10^{-12}$ & $-0.06496$ & $0.06419$ \\
$V\cup\bar V$ & $8.314\times10^{-12}$ & $-0.00038$ & $-0.00038$ \\
$4\pi$ & $2.293\times10^{-10}$ & $0.00899$ & $0.00899$ \\

\end{tabular}
\end{ruledtabular}
\end{table}

At coincident centers a nonzero $\Delta\mu_z$ supplies another independent phase, $\Delta\mu_z(\phi_1-\phi_2)/2$. Holding it fixed while reversing $h$ can produce an odd part even in a two-spin correlation. We define
\begin{equation}
 T_{ij}^{\rm odd}=
 \frac{\Tr[(\sigma_i\otimes\sigma_j)R_{\rm o}]}{\mathcal P_{\rm even}} .
\end{equation}
For example, in B with FT and $\Delta\mu_z=2$, comparing $(m_{1,z},m_{2,z})=(2,0)$ with $(0,-2)$ gives $T_{xz}^{\rm odd}=0.0043$ in $W$ at $q=0.5$. Comparing $(2,0)$ with $(-2,0)$ reverses both phase labels and the difference vanishes.

The mixed-axis effect is larger in A, for which the two beams also have different Jones vectors. Table~\ref{tab:relative} shows opposite changes of about $6.5\%$ in the $xz$ and $zx$ responses in a window about $\hat{\bm y}$. Interchanging the lepton directions transposes the correlation tensor. Adding the antipodal window therefore removes the antisymmetric part and leaves a small common residual. The full sphere retains a symmetric contribution of about $0.009$. In contrast, for the equal projections in B the odd correlation vanishes at each momentum while the odd single-spin response survives angular integration.

\begin{table}[b]
\caption{Probability per incident pair for B with UP, $w=0.08$, $q=0.5$ and full relative solid angle. The first two rows refer to locally oriented boxes centered at the stated pair azimuth. The last accepts all pair azimuths within a finite radial band.}\label{tab:coverage}
\begin{ruledtabular}
\begin{tabular}{cccc}
Region & Ring $h=0$ & Ring $h=1$ & Two lobes\\
\hline
$0^\circ$ & $2.504\times10^{-11}$ & $2.310\times10^{-11}$ & $6.164\times10^{-10}$ \\
$60^\circ$ & $2.577\times10^{-11}$ & $2.377\times10^{-11}$ & $1.589\times10^{-17}$ \\
Annulus & $2.004\times10^{-9}$ & $1.849\times10^{-9}$ & $3.366\times10^{-9}$ \\

\end{tabular}
\end{ruledtabular}
\end{table}

A final comparison separates phase winding from angular coverage. In B with UP and $w=0.08$ we compare two uniform rings to packets concentrated about the central paths. For each photon we multiply the zero-winding amplitude by the sum of two equal, real Gaussians $\exp[-\Delta\phi^2/(4\sigma_\phi^2)]$, where $\Delta\phi$ is the shortest angular distance from $+\delta$ or $-\delta$ and $\sigma_\phi=0.20$ rad. We renormalize each packet. The two lobes are mutually coherent and have no definite winding label.

Table~\ref{tab:coverage} compares boxes of Eq.~(\ref{eq:box}) rotated with their central transverse momentum, and an annulus with $|K_\perp-K_{\perp,\rm ref}|\le q\sigma_\perp$ and unrestricted $\phi_K$. The mass and longitudinal cuts are unchanged. Concentrating the photons in two lobes raises the yield by a factor of 24.6 relative to the unwound ring in the aligned box. Rotating the box by $60^\circ$ places the required momenta far into the tails of the lobes. Over the annulus the two lobes still yield 1.68 times as many pairs as the unwound ring. The annulus still selects the magnitude of the total transverse momentum. For two photons drawn from opposite lobes this magnitude is close to $2\kappa_0\cos\delta$, the center of the band. The enlarged azimuthal range therefore retains a preference for the opening angle between the lobes. The rings give similar yields in both local boxes, and adding unit winding reduces their annular yield by about $8\%$. Thus concentrating the angular spectrum favors a particular direction, while changing the winding at fixed spectrum acts through interference within each accepted momentum.
\section{Conclusions}

The two incident configurations of an equal-radius Bessel collision provide a useful way to isolate the role of radial coherence. At equal radii the azimuths of the two photons depart from the pair azimuth by equal and opposite angles. A common change of their angular momentum projections then has no effect on momentum-resolved spin measurements. A finite radial spectrum breaks this cancellation for individual photon pairs. The same measured electron and positron momenta now receive amplitudes with different common phases.

For linearly polarized plane-wave components, the tree-level spin kernel admits a real triplet and an imaginary singlet. Each incident momentum pair separately gives unpolarized leptons. In the packet, the cosine and sine moments of the triplet sample different orientations of the polarization vectors. Their transverse components can acquire a relative phase and interfere in the two parallel-spin amplitudes with opposite signs. This part of the spin difference is even under exchange of the outgoing directions. It survives the angular averaging that cancels the singlet--triplet contribution to the polarization.

The absolute value and sign of the common projection play distinct roles. For the coincident fixed-projection packets studied here, changing both projections from zero to unity removes nearly a third of the pairs in the largest bin but increases the number with parallel spins by about $15\%$. Reversing both projections interchanges the two parallel-spin yields, which differ by a factor of 5.33. With all relative directions accepted in that finite four-momentum bin, each lepton has about $53\%$ polarization along the common axis at a pair probability of $5.85\times10^{-8}$.

The magnitude of this effect depends on how the incident field is assembled. Continuing the same Jones coefficients around the cone with a different angular dependence can leave the transverse amplitudes a quarter cycle apart yet strongly suppress their product. Even a partition that preserves the coherence of the two central paths can remove a substantial part of the polarization. A transverse displacement changes the interference again, with distinct effects on the spin difference and the total yield. Together these comparisons identify what the spin measurement resolves in a collision of structured photons. It is sensitive both to the phase variation across the radial spectrum and to the vector polarization carried by the momenta that interfere.

\par\medskip\begingroup\interlinepenalty=10000\noindent
\textit{Disclosure.}\enspace
ChatGPT and Gemini assisted with the theoretical derivations,
numerical calculations and checks, literature review,
figure preparation, and manuscript writing.\par\endgroup

\appendix

\section{Spin amplitudes and symmetry relations}\label{app:spin}
In the pair frame put $E=M/2$, $T=\bm\sigma\cdot\tht$ and $\lambda_p=\beta/(1+r)$. For physical rest spinors $\chi_-$ and $\chi_+$ we take
\begin{equation}
 u=\sqrt{E+m_e}\binom{\chi_-}{\lambda_p T\chi_-},\qquad
 v=\sqrt{E+m_e}\binom{-\lambda_p T\eta}{\eta},
\end{equation}
where $\eta=-\ii\sigma_y\chi_+^*$ has the opposite spin expectation to $\chi_+$. Set $A_a=\bm\sigma\cdot\bm a$, $A_b=\bm\sigma\cdot\bm b$, and $Q_t=\bm\sigma\cdot\bm q_t$. The internal energy is zero. Stripping the external normalizations, the numerator between $\chi_-^\dagger$ and $\eta$ in the first diagram is
\begin{equation}
 A_a Q_t A_b-\lambda_p^2 T A_a Q_t A_b T
 +m_e\lambda_p\{A_a A_b,T\}.
\end{equation}
Exchange $\bm a,\bm b$ and send $\nh\to-\nh$ for the second diagram. The triple product has scalar part $-\ii(\bm a\times\bm b)\cdot\bm q_t$ and vector part
$(\bm a\cdot\bm q_t)\bm b+(\bm b\cdot\bm q_t)\bm a-(\bm a\cdot\bm b)\bm q_t$.
For a vector $\bm v$, conjugating $\bm\sigma\cdot\bm v$ by $T$ reflects $\bm v$ about $\tht$. Combining the denominators $-2E^2(1\mp\beta c)$, restoring $E+m_e$ and multiplying on the right by $-\ii\sigma_y$ gives the spin coefficient matrix
\begin{equation}
 \frac{1}{\sqrt2}(g_S I_2+\bm g_T\cdot\bm\sigma)\ii\sigma_y
\end{equation}
with Eq.~(\ref{eq:kernel}). Its rows label the electron. The vector part of the product with its adjoint is proportional to $2\Real(g_S^*\bm g_T)+\ii\bm g_T\times\bm g_T^*$, zero for the real polarization kernel. The two reduced spins then have equal eigenvalues within each spin space.

Complex conjugation followed by $U$ gives a minus sign on $\ket S$ and a plus sign on each $\ket{T_i}$. The kernel is invariant under this operation because $g_S$ is imaginary. Complex conjugating all scalar weights therefore implements the operation on $A$, up to a path-independent phase. Since $\sigma_y\sigma_i^*\sigma_y=-\sigma_i$, the one-spin and two-spin terms have opposite parities under this change. The argument involves no interchange of incoming and outgoing states.

For coincident packets with real envelopes and zero $\Delta\mu_z$, reversing $h$ suffices. A nonzero difference must in general be reversed as well. A displacement $\bm b_i$ adds $\exp(-\ii\bm k_{i\perp}\cdot\bm b_i)$, so a relative displacement must also change sign. A common translation contributes only an overall phase at fixed $Q$. For elliptical polarization one must conjugate the polarization vectors, equivalent here to interchanging and conjugating the helicity coefficients up to a common sign. These conditions specify how to implement conjugation when other phases are present.

For the identical FT spectra and Jones coefficients of Sec.~\ref{sec:results}, let $O$ be a rotation by $\pi$ about $x$. Rotation and interchange of the two beams map $\phi_1,\phi_2$ to $-\phi_2,-\phi_1$. Each local spherical basis vector acquires a minus sign relative to its rotated counterpart. The two signs cancel in the amplitude. The preparation maps to $-h$ and the spin projection along $z$ changes sign. Combining this with Eq.~(\ref{eq:flip}) and the outgoing exchange gives
\begin{equation}
 L_z^-(Q,\tht;h)=L_z^-(OQ,O\tht;h)
 = L_z^+(OQ,-O\tht;h).
 \label{eq:reflect}
\end{equation}
Here $OQ$ leaves $Q^0$ unchanged. The bin is symmetric under $(Q_y,Q_z)\to(-Q_y,-Q_z)$, and $-O\tht=(-t_x,t_y,t_z)$ maps $W$ onto itself. This proves the single-window cancellation used in Sec.~\ref{sec:results}.

At $\refq$ with $t_x=0$, the transformation of the incident variables at fixed $\tht$ is $\nh\to-O\nh$, $(\bm a,\bm b)\to(-O\bm b,-O\bm a)$. Equation~(\ref{eq:kernel}) leaves $g_S$ invariant and sends $\bm g_T\to-O\bm g_T$. The measure is unchanged and $\Sigma$ reverses. Consequently $u_{T_x}$ is imaginary while $u_{T_y}$ and $u_{T_z}$ are real in the phase convention of Eq.~(\ref{eq:moments}). The sine moment vanishes at $h=0$.

\section{Phase space and numerical implementation}\label{app:phase}
For two particles with total timelike momentum $Q$, use
\begin{equation}
 \dd\Phi_2=(2\pi)^4\delta^4(Q-p_1-p_2)[\dd p_1][\dd p_2].
\end{equation}
In the rest frame the spatial delta function fixes the second momentum. The energy delta function fixes the magnitude of the first with derivative $|\bm p_1|(1/E_1+1/E_2)$. This gives $\dd\Phi_2=|\bm p_1|\dd\Omega/(16\pi^2M)$. The incident massless pair gives Eq.~(\ref{eq:amp}). Inserting $\dd^4Q/(2\pi)^4$ for the outgoing pair and using $\dd Q^0=M\dd M/Q^0$ at fixed $\bm Q$ gives
\begin{equation}
 [\dd p_-][\dd p_+]=
 \frac{M\beta\,\dd M\,\dd^3 Q\,\dd\Omega_f}
 {(2\pi)^4\,32\pi^2Q^0},\qquad M\ge 2m_e .
 \label{eq:phase}
\end{equation}
The angular measure is $\dd(\cos\thetaf)\,\dd\phi_f$ with increasing integration limits. Each normalized packet coefficient has units of inverse energy, so Eq.~(\ref{eq:phase}) supplies the four powers of energy needed in Eq.~(\ref{eq:response}).

To determine the incoming integration domain set $\bm v=\bm Q/Q^0$, $\gamma=Q^0/M$ and $a_v=\gamma^2/(\gamma+1)$. Boosting the photons to the laboratory gives
\begin{equation}
 \bm k_{1,2}=\tfrac M2[\gamma\bm v\pm
 (\nh+a_v\bm v(\bm v\cdot\nh))].
\end{equation}
Both hemisphere restrictions hold if
\begin{equation}
 (1+a_v v_z^2)\cos\vartheta+
 a_v v_z(v_x\cos\varphi+v_y\sin\varphi)\sin\vartheta
 >\gamma|v_z|,
\end{equation}
where $(\vartheta,\varphi)$ are the angles of $\nh$. Writing the left side as $C\cos(\vartheta-\vartheta_0)$ gives both endpoints by intersecting $|\vartheta-\vartheta_0|<\arccos(\gamma|v_z|/C)$ with $[0,\pi]$ for $C>\gamma|v_z|$. For smaller $C$ the support is empty. After boosting a laboratory polarization to the pair frame we subtract $\epsilon^0 k^\mu/k^0$ from it in that frame. This gauge change restores a purely spatial vector.

The narrow-width result follows by expanding at $\refq$ about $d_x=0$, $d_y=\pm\kappa_0\sin\delta$. At fixed $Q$ a small $d_x$ changes the two energies oppositely, so the common longitudinal momentum magnitude has no linear variation with $d_x$ at either root. The linear changes of the radii are $\pm d_x\cos\delta$ plus a term common to both from the shift of $d_y$. Thus the product of the envelopes contains $\exp[-d_x^2\cos^2\delta/(2\sigma_\perp^2)]$ at quadratic order. Since $\Sigma=\mp2d_x\sin\delta/\kappa_0+O(|\Delta\bm d|^2/\kappa_0^2)$, its leading variance is $4w_\perp^2\tan^2\delta$ at either root. The even part of the amplitude receives $-h^2/2$ times this variance times the leading amplitude. Terms linear in $h$ from gradients of the kernel or measure start at second order in width and cancel in the sign-averaged density at that order. Squaring gives Eq.~(\ref{eq:narrow}). Odd orders in the local Gaussian expansion integrate to zero.

For the laboratory spin comparison, let $B_c(p)$ take the massive particle from rest to $p$ by a rotation-free boost and $\Lambda$ take the pair frame to the laboratory. Factoring the boost to the final momentum out of $\Lambda B_c(p_\pm^*)$ leaves the rest-frame rotation~\cite{Vortex38}
\begin{equation}
 W_\pm=B_c^{-1}(p_\pm)\Lambda B_c(p_\pm^*),\qquad
 p_\pm=\Lambda p_\pm^* .
\end{equation}
We apply $D^{(1/2)}(W_-)\otimes D^{(1/2)}(W_+)$ to each amplitude before integration. On a common fifth-order grid at $q=2$ and full relative solid angle, the polarization changes from 0.52636 in the pair frame to 0.53285 in the laboratory with the same probability $5.8496\times10^{-8}$ in both frames. Direct laboratory spinors reproduce the rotated amplitude to within $2.1\times10^{-15}$ in relative norm at a test point.

We work in units of the electron mass and use $m_e=0.51099895\MeV$ for conversion to laboratory momenta. The coupling is fixed by $\alpha^{-1}=4\pi/e^2=137.035999084$. We integrate the packet amplitude by Gauss--Legendre quadrature. Within the physical angular domain we use a coarse grid to locate the peaks of $G_1G_2$ and restrict the integration to padded intervals around them. For sector projections the intervals are split at the laboratory sector boundaries of both photons. For Table~\ref{tab:yield}, we use incoming polar and azimuthal orders $(36,44)$, outgoing orders $(12,12)$ per window or $(16,24)$ for the full sphere, and order 7 in each of the four bin variables. Table~\ref{tab:spin} uses $(40,48)$, $(24,32)$ and order 6, respectively.

We test the angular integrations separately where the acceptance or the preparation breaks azimuthal symmetry. For Fig.~\ref{fig:sectors} the outer order is 5. With 48 polar nodes, the segmented calculations at outer orders 4 and 5 agree in all four polarizations to within $5.2\times10^{-5}$. For the split semicircles, 14 nodes per azimuthal segment reproduce the quoted result. The annulus in Table~\ref{tab:coverage} uses the measure $K_\perp\dd K_\perp\dd\phi_K$ with 72 periodic azimuths. With third order in the other three variables, increasing the number of azimuths from 72 to 96 or shifting the periodic grid by half a step leaves the ratio of the two-lobe to the unwound-ring probability unchanged at 1.67982. For Table~\ref{tab:relative}, raising the outer order from 4 to 6 changes $T_{xz}^{\rm odd}$ by less than $2\times10^{-6}$ in $V$.

An independent integration of Eq.~(\ref{eq:kernel}) at three directions, including the peak in Fig.~\ref{fig:angular}, agrees with the Dirac amplitudes within $1.7\times10^{-6}$ in relative norm.

At $q=2$ over the full sphere, raising the outer order from 5 to 7 changes $\PB$ by $-7.2\times10^{-5}$ in relative terms and $P_z^-$ by $-9.5\times10^{-6}$ in absolute terms. At order 5, raising the incident orders to $(48,56)$ or the outgoing orders to $(24,32)$ changes $P_z^-$ by less than $10^{-6}$. Eight independently scrambled Sobol samples of 256 points in the four bin variables give $(5.8488\pm0.0021)\times10^{-8}$ and $0.52612\pm0.00016$, respectively, where the errors are standard errors of the means.

At fixed angular window and away from threshold the leading probability is proportional to $q^4$. The four symmetric intervals cancel first derivatives of the integrand, so the relative correction starts at order $q^2$. For an absolute normalization check we compare the probability in $W$ with the central angular integral times the Jacobian in Eq.~(\ref{eq:phase}) and the four-dimensional bin volume. The fractional difference falls from $2.04\times10^{-5}$ to $5.10\times10^{-6}$ when $q$ decreases from 0.01 to 0.005.

\bibliography{references}
\end{document}